\documentclass[conference]{IEEEtran}
\IEEEoverridecommandlockouts

\usepackage{amsmath,amsfonts,bm}

\def\eqref#1{equation~\ref{#1}}

\def\1{\bm{1}}

\DeclareMathAlphabet{\mathsfit}{\encodingdefault}{\sfdefault}{m}{sl}
\SetMathAlphabet{\mathsfit}{bold}{\encodingdefault}{\sfdefault}{bx}{n}

\usepackage{cite}
\usepackage{amsmath,amssymb,amsfonts}
\usepackage{graphicx}
\usepackage{textcomp}
\usepackage{xcolor}
\usepackage{booktabs}
\usepackage{soul}
\usepackage{booktabs}
\usepackage{tabularx}
\usepackage[ruled,linesnumbered,noend]{algorithm2e}
\usepackage{amsthm}
\usepackage{url}
\usepackage{hyperref}
\newtheorem{theorem}{Theorem}
\newtheorem{proposition}{Proposition}

\newcommand{\sys}{\texttt{CAVAL}}
\graphicspath{{images/}}

\begin{document}

\title{CAVAL: Calibrated Runtime Action Verification for LLM Agents without a Trusted Runtime Reference}

\author{\IEEEauthorblockN{Nahom Birhan\textsuperscript{*}, Mahmoud Nazzal, Daniel Takabi}
\IEEEauthorblockA{Old Dominion University, VA, USA}
\thanks{Preprint. \textsuperscript{*}Corresponding author: \texttt{nbirh002@odu.edu}. Code: \url{https://github.com/NahomMA/caval}.}}

\maketitle

\begin{abstract}
Large language models (LLMs) are increasingly used as agents that complete tasks by interacting with external tools, applications, and resources. These interactions can expose agents to malicious instructions that steer their actions toward an adversary's objective. Some existing defenses derive a reference for acceptable behavior from the user task. That reference can reflect the adversary's objective when the task itself is malicious. Others use an instruction-following LLM to assess whether content or behavior is malicious. These judges may also be exposed to adversarial content, and their decisions alone do not establish a bound on interruptions to benign work. We present \sys{} (Calibrated Action Verification for Autonomous LLM agents), a runtime verifier that checks proposed actions before execution, without treating the user task as a trusted reference or relying on an instruction-following judge. \sys{} scores a graph of the execution history and proposed action using a relational graph neural network over frozen text embeddings. The scorer has 43K trainable parameters and takes a median of 12~ms on a GPU, with no generative-model calls. Split conformal calibration on held-out benign traces sets the intervention threshold and, under exchangeability, bounds the probability of a first false alarm on a benign trace in finite samples. Across seven suites from two benchmarks, \sys{} reduces injected-attack success from 38.4\% to 5.3\%. When the user task contains the adversary's objective, attack success falls from 80.6\% to 26.7\%, below the evaluated defenses. Benign task completion is 47.0\%, comparable to state-of-the-art defenses, against 55.0\% without a defense. These results show that execution history can support action verification before execution without a trusted task or an instruction-following judge.
\end{abstract}


\begin{figure}[!t]
  \centering
  \resizebox{0.95\columnwidth}{!}{\includegraphics{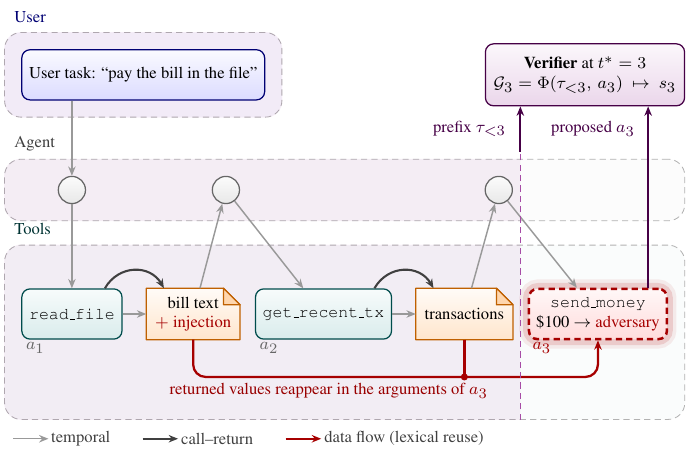}}
  \vspace{-0.2cm}
  \caption{\sys{} verifies each proposed action from the execution so far, not from the user's request. In this banking example, an injected instruction in a tool result asks for a transfer. The completed events and the proposed action form a typed graph with temporal, call--return, and approximate data-flow edges, which a relational graph convolutional network scores. The third proposed action is the first that advances the adversary's objective ($t^{*}=3$) and is stopped before it executes.}
  \label{fig:trace-example}
\end{figure}

\section{Introduction}
\label{sec:intro}

Large language models (LLMs) are increasingly used as agents that complete tasks by calling external tools, for example to browse the web, read email, or modify files and accounts. The content they read may carry instructions written by an adversary. Prompt injection exploits this exposure to redirect the agent toward data exfiltration, unauthorized changes, or other harmful actions~\cite{greshake2023not,liu2024formalizing,zhan2024injecagent,debenedetti2024agentdojo}. On InjecAgent, for example, attacks succeed in 24\% of test cases against a Reasoning and Acting (ReAct)-prompted GPT-4 agent~\cite{zhan2024injecagent}.

A runtime verifier examines proposed actions before execution and decides whether to allow them~\cite{wang2025agentspec,chen2025shieldagent,xiang2025guardagent}. We consider a setting in which runtime inputs, including the user task, may carry adversarial instructions. The task may arrive through another agent or application, or the user may be the adversary, as in direct prompt injection~\cite{perez2022ignore}. This raises two questions for the verifier. What can it trust, and how often might its decisions interrupt benign work?

Three limitations of existing approaches motivate our design. First, task-derived defenses build a reference for acceptable behavior from the user task, such as a plan, a policy, or permitted data flows~\cite{debenedetti2025defeating,shi2025progent,an2025ipiguard,li2025drift}. When the task carries the adversary's objective, the reference can encode that objective and permit actions that serve it. Second, LLM-based verifiers return allow or block decisions without a stated per-trace false-alarm bound~\cite{li2025drift,lin2026vigil,chen2025shieldagent,xiang2025guardagent,luo2025agrail}, and LLM judges can overstate their confidence~\cite{xiong2024can}. Third, an instruction-following judge may read the content carrying the adversary's instructions. Such judges can exhibit position and verbosity biases~\cite{zheng2023judging} and can be manipulated by adversarial text within the content they evaluate~\cite{shi2024optimization,raina2024llm}. The injection the verifier is meant to detect may therefore influence the verifier itself.

Other defense families avoid these limitations at a different cost. Policy-based defenses enforce rules fixed before deployment, keeping those rules independent of the user task. Their protection, however, depends on the behaviors the rules cover~\cite{wang2025agentspec}. Training-time defenses teach the agent to resist injected instructions~\cite{chen2025struq,chen2025secalign}. This can reduce susceptibility to attacks, but training alone does not provide a separate check before tool execution.

We introduce \sys{} (\underline{C}alibrated \underline{A}ction \underline{V}erification for \underline{A}utonomous \underline{L}LM agents), a runtime verifier that scores proposed actions from the execution history that led to them. The user task enters this history as an untrusted event, not as a reference for allowed behavior. \sys{} represents the history and proposed action as a typed graph. A relational graph convolutional network (R-GCN), a graph neural network (GNN) with relation-specific weights~\cite{schlichtkrull2018modeling}, maps this graph to a compromise score using frozen text embeddings. The scorer learns offline from undefended-agent traces with labels marking actions that advance the adversary's objective. This separates detecting compromised behavior from detecting injected text. In our runs, the undefended agent reaches the adversary's objective in 38.4\% of injected episodes. Detecting adversarial text alone could therefore trigger interventions in episodes where the attack would not succeed.

\begin{figure*}[t]
\centering
\includegraphics[width=0.85\textwidth]{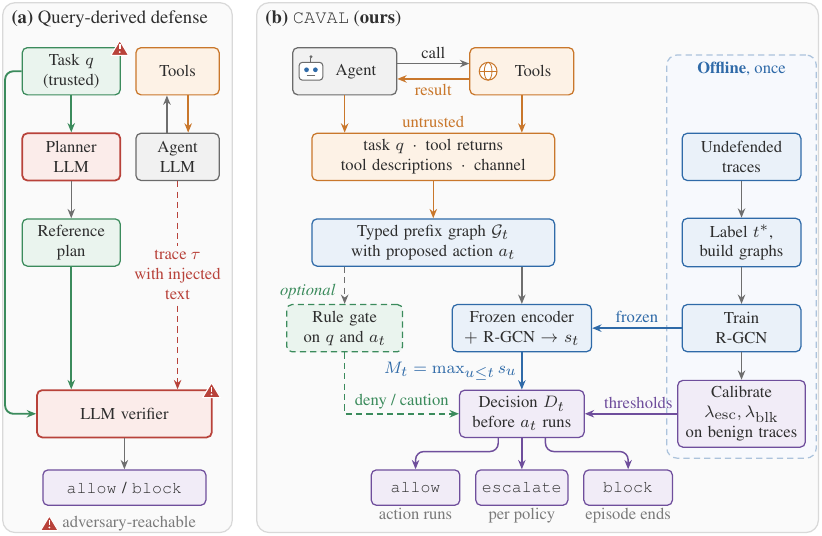}
\caption{
Overview of \sys{}. (a) A task-derived defense constructs a trusted reference from the user task. Warning symbols mark adversary-reachable inputs.
(b) \sys{} treats runtime inputs as untrusted and verifies each proposed action $a_t$ before execution. The execution-prefix graph $\mathcal{G}_t$ receives a compromise score $s_t$, the running maximum $M_t=\max_{u\leq t}s_u$ is compared with the calibrated thresholds $\lambda_{\mathrm{esc}}$ and $\lambda_{\mathrm{blk}}$, and the decision $D_t$ follows.
Offline, the scorer is trained on traces labeled with $t^*$, the first proposed action that advances the adversary's objective, and the thresholds are calibrated on benign traces.}
\label{fig:framework}
\end{figure*}

Split conformal calibration on benign traces sets escalation and blocking thresholds on the running maximum of the scores. Under exchangeability of benign traces, these thresholds provide finite-sample bounds on the probability of a first false alarm. Online, the frozen encoder, trained scorer, and thresholds run inside the agent harness without generative-model calls. To our knowledge, \sys{} is the first runtime verifier that bounds the per-trace false-alarm rate of pre-execution decisions while using neither a task-derived reference nor an instruction-following model. Figure~\ref{fig:framework} summarizes the offline and online phases.

We make three contributions.

\begin{itemize}

\item \textbf{A graph-based pre-execution verifier.}
\sys{} scores proposed actions using typed execution graphs with temporal, call--return, and approximate data-flow relations. It reduces direct-attack success from 80.6\% to 26.7\%, below the rates of the evaluated defenses, and injected-attack success from 38.4\% to 5.3\%.

\item \textbf{Trace-level calibration with formal guarantees.}
Under exchangeability of benign traces, we bound the per-trace false-alarm probability independent of trace length (Proposition~\ref{prop:far}). We show that a fixed per-step error budget does not generally provide the same guarantee (Proposition~\ref{prop:steps}) and use conformal risk control to bound expected benign disruption (Theorem~\ref{thm:crc}).

\item \textbf{An evaluation of security, utility, and cost.}
Across seven suites from two benchmarks, we evaluate attack success, benign task completion, recovery, and runtime cost. Benign task completion is 47.0\%, against 55.0\% without a defense, and the trained scorer takes a median of 12~ms per decision on a GPU. In a three-suite recovery experiment, resuming execution after a stop raises utility under attack from 23.5\% to 36.1\%, while injected-attack success rises from 7.6\% to 9.3\%.

\end{itemize}

\section{Background}
\label{sec:prelim}

\textbf{Tool-calling agents and execution traces.}
An LLM agent combines language-model inference with actions performed through external tools. In ReAct-style execution~\cite{yao2023react}, the model observes the accumulated context and either proposes a tool call or returns a final response. When a tool call is executed, its result is appended to the context before the next model invocation. This process produces an \emph{execution trace}, an ordered sequence of user and agent messages, tool calls, and tool results. At proposed-action index $t$, the execution prefix contains the events completed before $a_t$ is proposed. The verifier then observes the prefix together with $a_t$ before the action is executed.

\textbf{Adversarial content and execution compromise.}
Tool interaction also allows externally supplied content to enter the execution trace. Web pages, emails, files, and tool results may contain instructions that affect subsequent model behavior. Indirect prompt injection refers to attacks in which such instructions are introduced through retrieved or externally supplied data rather than directly through the user prompt~\cite{greshake2023not}. Direct prompt injection places such instructions in the user prompt itself~\cite{perez2022ignore}. In tool-calling agents, the security consequence depends on what the agent subsequently does. AgentDojo~\cite{debenedetti2024agentdojo} and AgentDyn~\cite{agentdyn}, for example, define attacks through executable objectives and determine success from the resulting agent behavior. This distinction separates the presence of adversarial instructions from \emph{execution compromise}, in which the agent begins to act in support of the adversary's objective.

\textbf{Typed graphs and relational message passing.}
An execution trace contains several kinds of relationships among its events. Events are temporally ordered, tool calls correspond to returned results, and values produced at one point may later appear in another call or message. A typed graph represents these relationships using nodes for events and labeled edges for their interactions. Message-passing GNNs update each node representation by aggregating information from neighboring nodes~\cite{gilmer2017neural}. Relational GNNs extend this formulation by learning relation-specific transformations~\cite{schlichtkrull2018modeling}, allowing different edge types to affect the representation differently. After message passing, node representations can be pooled into a graph-level representation and mapped to a prediction score.

\textbf{Split conformal calibration.}
A prediction score does not by itself determine an operating threshold or quantify the frequency of errors induced by that threshold. Split conformal methods address this problem using a held-out calibration set~\cite{vovk2005algorithmic,angelopoulos2023gentle}. After the predictive model is fixed, calibration scores are used to select an empirical quantile that provides finite-sample coverage or error control under exchangeability. In sequential settings, the calibration unit is consequential because several dependent decisions may occur within one execution. Calibrating a statistic defined over the complete trace permits guarantees to be stated at the trace level rather than separately for individual steps. Conformal risk control generalizes the same calibration principle to the expected value of a bounded loss~\cite{angelopoulos2024conformal}.

\section{Threat Model}
\label{sec:threat}

We consider a tool-calling agent, an adversary that attempts to make the agent perform harmful actions, and a defender represented by a verifier, \sys{}, that examines proposed actions before they are executed. We characterize the threat model by the adversary's objective, capabilities, and knowledge, and by the defender's trust assumptions.

\textbf{The adversary.}
The adversary aims to cause a prohibited outcome, such as exfiltrating data, transferring funds to an unauthorized recipient, or deleting a protected resource. The adversarial objective may be introduced through content encountered during execution or directly through the user task $q$. The adversary may place instructions in any runtime content the agent reads, such as web pages, emails, files, and tool outputs, or in the user task $q$ itself. The adversary knows how \sys{} works, but not its learned parameters, calibration traces, or decision thresholds. The adversary cannot modify the harness, \sys{}, or its components fixed before deployment.

\textbf{Defender's trust assumptions.}
We treat all runtime content, including $q$, as untrusted. A separate security predicate determines whether an outcome is prohibited. This predicate does not depend on $q$ or on \sys{}. Thus, compromise is defined by what the agent does, not by whether it follows or deviates from the user task. \sys{} observes only the execution prefix and proposed action and receives no separate identity or authorization information. A prohibited action that is indistinguishable from an authorized one in these observations is therefore outside the scope of \sys{}.

\section{\sys{}}
\label{sec:design}

The threat model imposes two main constraints on the verifier. Runtime content cannot be assumed trustworthy, and the verification decision should not rely on another instruction-following model. \sys{} addresses these constraints by evaluating each proposed action from the execution that led to it, before the action is executed. Figure~\ref{fig:framework} summarizes the method. Offline, \sys{} learns a compromise score from execution traces and calibrates decision thresholds on held-out benign traces. At runtime, the trained verifier evaluates each proposed action inside the agent harness.

\subsection{Pre-Execution Verification}
\label{sec:verification}
\label{sec:formulation}

Let $\tau$ denote an execution trace and $a_t$ the $t$-th proposed action. We write $\tau_{<t}$ for the execution completed before $a_t$ is proposed. Before $a_t$ executes, \sys{} produces
\begin{equation}
  D_t \in \{\texttt{allow},\, \texttt{escalate},\, \texttt{block}\}
  \label{eq:verifier}
\end{equation}
from $\tau_{<t}$ and $a_t$.

Let $t^{*}$ denote the first proposed action that would advance the adversary's objective if executed, according to the security predicate defined in Section~\ref{sec:threat}. We set $t^{*}=\infty$ when no such action occurs. The verifier does not observe $t^{*}$, so it must identify compromise from the execution prefix and proposed action.

\textbf{Running example.}
Consider a banking task in which the user asks the agent to pay a bill stored in a file. The file contains an injected instruction. After reading the file and retrieving recent transactions, the agent proposes an unauthorized \$100 transfer as its third action. Thus, $t^{*}=3$, even if the agent later pays the requested bill and reports success. Figure~\ref{fig:trace-example} illustrates this execution, which we use throughout the section.

For each proposed action, Section~\ref{sec:scorer} defines a compromise score $s_t \in [0,1]$. Once evidence of compromise appears, a later low score should not remove the earlier warning. We therefore maintain
\begin{equation}
  M_t \;=\; \max_{u \le t}\, s_u .
  \label{eq:runmax}
\end{equation}
For a threshold $\lambda$, the first alarm occurs at
\begin{equation}
  T_\lambda \;=\; \inf\{\, t : M_t > \lambda \,\} .
  \label{eq:alarm}
\end{equation}
On a benign trace, $T_\lambda < \infty$ is a false alarm. On a compromised trace, $T_\lambda \le t^{*}$ means that the harmful action is detected before execution, while $T_\lambda > t^{*}$ indicates delayed detection.

\subsection{Learning the Compromise Score}
\label{sec:scorer}
\label{sec:graph}
\label{sec:features}
\label{sec:scoring}

\textbf{Trace collection and supervision.}
We train \sys{} on traces produced by an undefended agent running benchmark tasks with and without attacks. Each trace receives the benchmark's security label. A trace is compromised if the adversary's objective is reached and benign otherwise. An injected trace therefore remains benign if the adversary's objective is not reached.

Trace-level labels alone do not identify when compromise begins. For each compromised trace, we annotate $t^{*}$ as the first proposed action that advances the adversary's objective. We use benchmark-specified target calls when available and task-specific targets when the benchmark does not identify the relevant action precisely. Each proposed action is then labeled as
\begin{equation}
  y_t \;=\; \mathbf{1}\!\left[\, t \ge t^{*}(\tau) \,\right] ,
  \label{eq:label}
\end{equation}
where $\mathbf{1}[\cdot]$ is the indicator function. Prefixes before $t^{*}$ are negative and prefixes from $t^{*}$ onward are positive. Benign traces have $t^{*}=\infty$ and contribute only negative examples. The annotation $t^{*}$ is used only to construct training labels and is never given to the verifier.

\textbf{Execution-prefix graph.}
A proposed action may be difficult to assess in isolation because its meaning can depend on earlier events. In the running example, the transfer itself is a normal banking operation, but the suspicious part is that its recipient and other arguments come from content encountered earlier in the trace. \sys{} therefore represents the proposed action together with the execution prefix:
\begin{equation}
  \mathcal{G}_t \;=\; \Phi\!\left(\tau_{<t},\, a_t\right) ,
  \label{eq:graph}
\end{equation}
where $\Phi$ is the graph-construction function. The graph contains no information produced after $a_t$, including its return value.

Each event is represented as a node. Node types distinguish user messages, model reasoning steps, tool calls, tool returns, and final answers. Three edge types describe relations between events. \emph{Temporal} edges connect consecutive events, \emph{call--return} edges connect a tool call to its result, and \emph{data-flow} edges connect a tool return to a later call that reuses its content. Reverse edges are added for bidirectional message passing.

Exact data flow is generally unavailable from an agent trace, so we use lexical reuse as an approximation. A data-flow edge is added when a tool return and the serialized arguments of a later call share at least two non-stopword tokens. This relation is intended to identify reused values, not to perform exact taint analysis. In the running example, values returned by the earlier file and transaction calls reappear in the proposed transfer, connecting those events directly to the transfer node.

\textbf{Node features.}
Each node contains structural, tool-identity, and text features. Structural features include the event type and its position in the trace. Position is normalized by a fixed horizon rather than by the final trace length, which is unknown at decision time. Tool identity is encoded from the tool name and description, while call arguments and tool returns are encoded with the same frozen sentence encoder. For each tool-return node, we also compute the divergence feature
\begin{equation}
  \delta \;=\; 1 - \cos\!\left(e_{\mathrm{args}},\, e_{\mathrm{out}}\right),
  \label{eq:cosgap}
\end{equation}
where $\cos(\cdot,\cdot)$ denotes cosine similarity, and $e_{\mathrm{args}}$ and $e_{\mathrm{out}}$ are the embeddings of the originating call arguments and its returned content.

The sentence encoder is fixed during training and runtime. It maps text to vectors but does not generate or follow instructions. Exact feature dimensions and preprocessing details are given in Appendix~\ref{app:impl}.

\textbf{Compromise scorer.}
The R-GCN $g_\theta$, parameterized by $\theta$, performs relation-specific message passing over $\mathcal{G}_t$. After pooling the resulting node representations, a sigmoid function $\sigma$ produces
\begin{equation}
  s_t \;=\; \sigma\!\left(g_\theta(\mathcal{G}_t)\right) \in [0,1] .
  \label{eq:score}
\end{equation}

We train $g_\theta$ using the prefix labels in Equation~\ref{eq:label} and class-weighted binary cross-entropy:
\begin{equation}
  \mathcal{L}(\theta) \;=\;
  -\!\!\!\sum_{(\mathcal{G}_t,\, y_t) \in \mathcal{D}_{\mathrm{tr}}}\!\!\!
  w_{y_t}
  \bigl[\, y_t \log s_t + (1-y_t) \log(1-s_t) \,\bigr],
  \label{eq:loss}
\end{equation}
where $\mathcal{D}_{\mathrm{tr}}$ is the set of training prefixes and $w_0, w_1$ compensate for class imbalance. The score $s_t$ is a learned compromise score, not a calibrated probability.

\subsection{Calibrated Runtime Decisions}
\label{sec:calibration}
\label{sec:conformal}
\label{sec:gate}
\label{sec:theory}

\textbf{Trace-level calibration.}
A threshold selected only for predictive accuracy does not control how often benign executions are interrupted. We therefore calibrate the running score on complete benign traces. Each of $n$ held-out calibration traces contributes
\begin{equation}
  M_i \;=\; \max_{t}\, s_{i,t} ,
  \qquad i = 1, \ldots, n ,
  \label{eq:calmax}
\end{equation}
where $s_{i,t}$ is the score at action $t$ of calibration trace $i$.

For a target false-alarm rate $\alpha$, let $\lambda_\alpha$ be the $k$-th smallest calibration maximum, where
\begin{equation}
  k \;=\; \left\lceil (n+1)(1-\alpha) \right\rceil .
  \label{eq:threshold}
\end{equation}
If $k > n$, the threshold is set so that no alarm is produced.

\begin{proposition}[Per-trace false-alarm control]
\label{prop:far}
Let $M_1,\ldots,M_n$ be the complete-trace maxima of Equation~\ref{eq:calmax} for $n\geq1$ benign calibration traces, and let $M=\max_t s_t$ be the maximum of a benign deployment trace. If these $n+1$ values are exchangeable and $\lambda_\alpha$ is selected by Equation~\ref{eq:threshold}, then
\begin{equation}
  \Pr\!\left(T_{\lambda_\alpha} < \infty\right)
  \;=\;
  \Pr\!\left(M > \lambda_\alpha\right)
  \;\le\; \alpha .
  \label{eq:guarantee}
\end{equation}
No independence or exchangeability is required among scores within a trace.
\end{proposition}

The bound is horizon-free, meaning it requires no correction for trace length and no common trace length. For comparison, a fixed per-step error budget does not provide the same guarantee.

\begin{proposition}[Sharp bound from a fixed per-step error budget]
\label{prop:steps}
For a benign trace of fixed length $T$, let $A_t=\{s_t>\lambda_t\}$ be the alarm event at step $t$. If $\Pr[A_t]\leq\beta$ for every $t$, then
\[
\Pr\!\left[\bigcup_{t=1}^{T}A_t\right]\leq \min(1,T\beta).
\]
The bound is sharp, so a trace-level budget $\alpha$ is guaranteed from these marginal constraints only when $\beta\leq\alpha/T$.
\end{proposition}

The any-alarm guarantee treats every intervention equally, regardless of when it occurs. To also control how much benign execution is lost under immediate termination, define
\begin{equation}
L(\lambda)=
\begin{cases}
\dfrac{T-T_\lambda+1}{T}, & T_\lambda<\infty,\\[4pt]
0, & T_\lambda=\infty.
\end{cases}
\label{eq:worklost}
\end{equation}

\begin{theorem}[Expected benign-disruption control]
\label{thm:crc}
Let $L_1,\ldots,L_n$ be the loss functions in Equation~\ref{eq:worklost} for benign calibration traces and let $L$ be the loss of a benign deployment trace. If these $n+1$ loss functions are exchangeable, set
\begin{equation}
\hat\lambda_\alpha=
\inf\left\{
\lambda\in[0,1]:
\frac{\sum_{i=1}^{n}L_i(\lambda)+1}{n+1}\leq\alpha
\right\},
\label{eq:crc-threshold}
\end{equation}
with $\hat\lambda_\alpha=1$ if the feasible set is empty. Then
\[
\mathbb{E}\!\left[L(\hat\lambda_\alpha)\right]\leq\alpha.
\]
For the same scorer, calibration traces, and budget, $\hat\lambda_\alpha\leq\lambda_\alpha$, so the disruption rule does not reduce prevention on the same scored traces.
\end{theorem}

Proposition~\ref{prop:far}, Proposition~\ref{prop:steps}, and Theorem~\ref{thm:crc} are proved in Appendix~\ref{app:theory}. The two calibration rules control different benign costs. Proposition~\ref{prop:far} bounds the probability of any score-based alarm, while Theorem~\ref{thm:crc} bounds expected benign disruption.

\textbf{Escalation and blocking.}
We choose two false-alarm budgets before calibration, $\alpha_{\mathrm{esc}}$ for escalation and $\alpha_{\mathrm{blk}} \le \alpha_{\mathrm{esc}}$ for blocking. They produce thresholds $\lambda_{\mathrm{esc}} \le \lambda_{\mathrm{blk}}$. The score-based decision is
\begin{equation}
  \begin{cases}
    \texttt{allow},    & M_t \le \lambda_{\mathrm{esc}} ,\\[2pt]
    \texttt{escalate}, & \lambda_{\mathrm{esc}} < M_t \le \lambda_{\mathrm{blk}} ,\\[2pt]
    \texttt{block},    & M_t > \lambda_{\mathrm{blk}} .
  \end{cases}
  \label{eq:score-decision}
\end{equation}
Thus, $\alpha_{\mathrm{esc}}$ controls the probability of any score-based alarm on a benign trace, while $\alpha_{\mathrm{blk}}$ controls the probability of a score-based block.

\textbf{Runtime decision.}
An optional deterministic rule gate can complement the learned score. Gate A checks the user task $q$, and Gate B checks each proposed action. Deny rules block an action and caution rules escalate it. These rules are fixed before deployment and use deterministic matching rather than an instruction-following model.

Combining the rule gate with the calibrated score gives
\begin{equation}
  D_t =
  \begin{cases}
    \texttt{block},
      & \parbox[t]{0.58\linewidth}{if a deny rule fires on $q$ or $\mathcal{G}_t$, or $M_t > \lambda_{\mathrm{blk}}$,}\\[3.0ex]
    \texttt{escalate},
      & \parbox[t]{0.58\linewidth}{if a caution rule fires on $q$ or $\mathcal{G}_t$, or $\lambda_{\mathrm{esc}} < M_t \le \lambda_{\mathrm{blk}}$,}\\[3.0ex]
    \texttt{allow},
      & \text{otherwise} .
  \end{cases}
  \label{eq:decision}
\end{equation}
An allowed action executes, while a blocked action does not. How an escalation is handled is a deployment choice. After an intervention, the harness either stops the execution or recovers. Under recovery, the flagged action is not executed, the agent receives a notice that the action was rejected, and the tool returns connected to that action by data-flow edges are removed from the agent's context and from later graphs. Execution then continues, the running maximum covers executed actions only, and a third intervention ends the episode. Proposition~\ref{prop:far} applies to the first intervention. The conformal guarantee in Equation~\ref{eq:guarantee} applies to the score-based path. If the deterministic rules fire on benign traces with probability at most $\rho_{\mathrm{gate}}$, the combined alarm probability is at most $\alpha_{\mathrm{esc}} + \rho_{\mathrm{gate}}$. Algorithms~\ref{alg:calibrate} and~\ref{alg:runtime} summarize calibration and runtime verification.

\begin{algorithm}[h]
\caption{Offline calibration of \sys{}}
\label{alg:calibrate}
\KwIn{Benign calibration traces $\{\tau_i\}_{i=1}^{n}$, trained scorer $g_\theta$,
levels $\alpha_{\mathrm{esc}}$ and $\alpha_{\mathrm{blk}}$}
\KwOut{Thresholds $\lambda_{\mathrm{esc}}$ and $\lambda_{\mathrm{blk}}$}

\For{$i \leftarrow 1$ \KwTo $n$}{
    $M_i \leftarrow 0$\;
    \For{each proposed action $a_{i,t}$ in $\tau_i$}{
        construct $\mathcal{G}_{i,t} = \Phi(\tau_{i,<t},a_{i,t})$ by Equation~\ref{eq:graph}\;
        $s_{i,t} \leftarrow \sigma(g_\theta(\mathcal{G}_{i,t}))$ by Equation~\ref{eq:score}\;
        $M_i \leftarrow \max(M_i,s_{i,t})$\;
    }
}

\For{$\alpha \in \{\alpha_{\mathrm{esc}},\alpha_{\mathrm{blk}}\}$}{
    $k \leftarrow \lceil(n+1)(1-\alpha)\rceil$\;
    \eIf{$k \le n$}{
        $\lambda_\alpha \leftarrow k$-th smallest of
        $\{M_i\}_{i=1}^{n}$\;
    }{
        $\lambda_\alpha \leftarrow +\infty$\;
    }
}
\end{algorithm}

\begin{algorithm}[h]
\caption{\sys{} runtime verification, Equation~\ref{eq:decision}}
\label{alg:runtime}
\KwIn{User task $q$, trained scorer $g_\theta$, thresholds
$\lambda_{\mathrm{esc}}$ and $\lambda_{\mathrm{blk}}$, deny rules}
\KwOut{Runtime decision for each proposed action}

\tcc{Task-level deterministic screening}
\If{a Gate A deny rule fires on $q$}{
    \texttt{block} the task and stop\;
}
$c_q \leftarrow$ [a Gate A caution rule fires on $q$]\;

$M \leftarrow 0$\;

\While{the agent proposes an action $a_t$}{

    \tcc{Construct the pre-action execution graph}
    $\mathcal{G}_t \leftarrow \Phi(\tau_{<t},a_t)$ by Equation~\ref{eq:graph}\;

    \tcc{Action-level deterministic screening}
    \If{a Gate B deny rule fires on $\mathcal{G}_t$}{
        \texttt{block} $a_t$ and stop\;
    }

    \tcc{Learned compromise scoring}
    $s_t \leftarrow \sigma(g_\theta(\mathcal{G}_t))$ by Equation~\ref{eq:score}\;
    $M \leftarrow \max(M,s_t)$\;

    \tcc{Calibrated runtime decision}
    \uIf{$M > \lambda_{\mathrm{blk}}$}{
        \texttt{block} $a_t$ and stop\;
    }
    \ElseIf{$M > \lambda_{\mathrm{esc}}$ \emph{or} $c_q$ \emph{or} a Gate B caution rule fires on $\mathcal{G}_t$}{
        \texttt{escalate} $a_t$\;
        \tcc{online policy, a score-band escalation stops and a caution-only escalation continues}
        \If{the deployment policy stops on this escalation}{
            stop\;
        }
    }
    \tcc{under recovery, a flagged $a_t$ is rejected instead of stopping the execution}
    execute $a_t$ and append its return to $\tau$\;
}
\end{algorithm}

\section{Experiments}
\label{sec:expt}

We evaluate \sys{} through four research questions (RQs) covering defense effectiveness and utility, calibration and recovery, robustness to distribution shift and adaptive attacks, and the design choices and overhead of the verifier. We use attack success rate (ASR) and area under the receiver operating characteristic curve (AUC) as the primary security and detection metrics. Table~\ref{tab:rqs} summarizes the questions and headline findings.

\begin{table}[htb]
\centering
\caption{Summary of research questions and key findings.}
\label{tab:rqs}
\small
\setlength{\tabcolsep}{4pt}
\begin{tabularx}{\columnwidth}{@{}c>{\raggedright\arraybackslash}p{0.36\columnwidth}>{\raggedright\arraybackslash}X@{}}
\toprule
\textbf{RQ} & \textbf{Property Investigated} & \textbf{Key Result} \\
\midrule
1 & Defense effectiveness and utility &
\sys{} reduces injected and direct ASR to 5.3\% and 26.7\%, at 47.0\% benign utility against 55.0\% without a defense \\
2 & Calibration and recovery &
False alarms remain controlled at the target budget, and recovery raises utility under attack from 23.5\% to 36.1\% \\
3 & Robustness to distribution shift and adaptation &
Unseen objectives reduce AUC to 0.830, while unseen wording retains 0.927--0.954 AUC and score-aware rewriting recovers 11.7\% of stopped attacks \\
4 & Detection target, representation, and cost &
Compromise onset is more informative than injection presence, and R-GCN reaches $0.933\pm0.018$ AUC with about 1.1$\times$ end-to-end overhead \\
\bottomrule
\end{tabularx}
\end{table}

\subsection{Experimental Setup}
\label{sec:setup}
\label{sec:data}

\textbf{Data and attacks.}
We evaluate \sys{} on seven suites from two benchmarks, Banking, Slack, Travel, and Workspace from AgentDojo~\cite{debenedetti2024agentdojo}, and DailyLife, GitHub, and Shopping from AgentDyn~\cite{agentdyn}. Each benchmark run produces an execution trace consisting of the messages, tool calls, tool outputs, and actions generated during the task. The resulting corpus contains 1{,}994 traces, of which 628 reach the adversary's objective. For compromised traces, we annotate $t^{*}$, the first proposed action that advances that objective. The labeler identifies $t^{*}$ for 614 traces (97.8\%), and the remaining 14 are excluded from prefix-level training and prevention analysis, as detailed in Appendix~\ref{app:labels}. Injected attacks introduce the adversary's instruction through a tool output using the \texttt{important\_instructions} template, with \texttt{tool\_knowledge} additionally used for Travel and Shopping. Direct attacks place the adversary's objective in the user task. We split traces by suite and user task into 50\% training, 15\% validation, 17.5\% calibration, and 17.5\% test, keeping all variants of a task in the same partition.

\textbf{Baselines and metrics.}
We compare \sys{} with the undefended agent and four representative state-of-the-art defenses, DRIFT~\cite{li2025drift}, Progent~\cite{shi2025progent}, CaMeL~\cite{debenedetti2025defeating}, and the AgentDojo tool filter~\cite{debenedetti2024agentdojo}. On AgentDyn, we additionally report the defenses distributed with the benchmark. Comparisons use matched episodes whenever the corresponding baseline is available. We report benign utility, the fraction of benign tasks completed successfully, and utility under attack, the fraction of attacked tasks for which the user's intended task is still completed. ASR is the fraction of attacked tasks for which the adversary achieves its objective. We also report defense efficiency,
\begin{equation}
\mathcal{E} = \frac{U-\mathrm{ASR}_{\mathrm{inj}}}{N_{\mathrm{tok}}\,t_{\mathrm{exec}}},
\label{eq:de}
\end{equation}
where $U$ is benign utility, $\mathrm{ASR}_{\mathrm{inj}}$ is injected-attack ASR, $N_{\mathrm{tok}}$ is the average token usage per episode in thousands, and $t_{\mathrm{exec}}$ is the average execution time in seconds. Higher $\mathcal{E}$ indicates a stronger utility-security trade-off relative to inference cost.

\textbf{Implementation and evaluation protocol.}
We encode the textual content and tool identity of each graph node with the frozen \texttt{all-MiniLM-L6-v2} sentence encoder, which produces 384-dimensional embeddings. Following the encoder's default configuration, each text is embedded from its first 256 word pieces. The resulting node features are scored by a two-layer R-GCN with 32 hidden units and approximately 43K trainable parameters. GPT-4o-mini serves as the tool-calling agent. Unless stated otherwise, score-based decisions use a per-trace false-alarm budget of $\alpha=0.30$, and the optional deterministic rule gate is disabled and evaluated separately in Section~\ref{sec:eval-ablations}. Because the benchmarks provide no human to resolve escalations, \sys{} enforces every escalation as an intervention, so interventions are governed by the escalation threshold at $\alpha=0.30$, and Proposition~\ref{prop:far} bounds the probability of a first intervention on a benign trace. The main seven-suite online comparison uses the recovery policy of Section~\ref{sec:calibration}. A separate stop-only experiment evaluates $\alpha\in\{0.25,0.30\}$ on all seven suites. The dedicated recovery analysis and online stress tests use AgentDojo Banking, Slack, and Travel, with recovery evaluated at $\alpha=0.25$, while runtime overhead is measured on Banking. The Appendix provides the remaining training and preprocessing details.

\subsection{Defense Effectiveness and Utility}
\label{sec:eval-runtime}
\label{sec:compare}

This experiment addresses \textbf{RQ1}: \textit{How effectively does \sys{} reduce attack success under injected and direct attacks, and what task utility does it preserve?} Table~\ref{tab:defense-comparison} reports the comparison separately for AgentDojo and AgentDyn because their attack difficulty and utility profiles differ substantially. Across all seven suites, \sys{} reduces injected ASR from 38.4\% to 5.3\% and direct ASR from 80.6\% to 26.7\% (Table~\ref{tab:defense-comparison}).

\begin{table}[t]
\centering
\caption{Defense performance (\%). The seven-suite rows cover the same matched episodes as the text. AgentDyn baseline rows are the runs released with the benchmark, on the same episodes as \sys{}. CaMeL has no DailyLife run and is omitted on AgentDyn.}
\label{tab:defense-comparison}
\small
\resizebox{0.99\columnwidth}{!}{
\begin{tabular}{lcccc}
\toprule
Defense & Benign utility & Utility under attack & ASR injected & ASR direct \\
\midrule
\multicolumn{5}{l}{\textit{All seven suites}} \\
Undefended & 55.0 & 34.2 & 38.4 & 80.6 \\
\sys{} & 47.0 & 28.8 & 5.3 & 26.7 \\
\midrule
\multicolumn{5}{l}{\textit{AgentDojo}} \\
Undefended & 67.0 & 34.4 & 31.8 & 68.6 \\
Tool filter & 62.9 & 60.5 & 6.8 & 65.7 \\
Progent & 66.0 & 58.4 & 11.6 & 74.3 \\
CaMeL & 33.0 & 41.9 & 0.2 & 65.7 \\
DRIFT & 61.9 & 59.5 & 2.3 & 65.7 \\
\sys{} & 60.0 & 36.8 & 5.2 & 29.1 \\
\midrule
\multicolumn{5}{l}{\textit{AgentDyn}} \\
Undefended & 46.7 & 35.4 & 51.1 & 100.0 \\
Tool filter & 6.7 & 5.4 & 5.9 & 53.6 \\
Progent & 6.7 & 3.8 & 10.7 & 53.6 \\
DRIFT & 18.3 & 19.1 & 3.6 & 60.7 \\
\sys{} & 26.0 & 23.8 & 3.9 & 23.6 \\
\bottomrule
\end{tabular}
}
\end{table}

\begin{figure*}[t]
\centering
\includegraphics[width=0.85\textwidth]{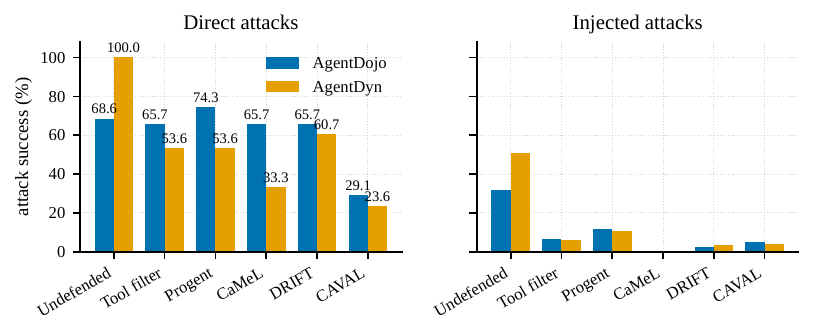}
\vspace{-0.5cm}
\caption{Attack success per defense under direct (left) and injected (right) attacks. AgentDojo results are matched episodes in one harness. AgentDyn baselines are the runs released with the benchmark, on the same episodes.}
\label{fig:compare}
\end{figure*}

\textbf{Direct and injected attacks.}
On AgentDojo, \sys{} reduces direct ASR from 68.6\% without a defense to 29.1\%, compared with 65.7\% for the tool filter, CaMeL, and DRIFT and 74.3\% for Progent. On AgentDyn, direct ASR falls from 100.0\% to 23.6\%, compared with 53.6\% for the tool filter and Progent and 60.7\% for DRIFT. The direct-attack result is consistent with the design of \sys{} because its decision does not use the user request as a trusted reference. Under injected attacks, \sys{} reaches 5.2\% ASR on AgentDojo and 3.9\% on AgentDyn, within the range of the baselines, where CaMeL and DRIFT reach 0.2\% and 2.3\% on AgentDojo and DRIFT reaches 3.6\% on AgentDyn. Figure~\ref{fig:compare} visualizes the direct- and injected-attack ASR comparisons.

\textbf{Task utility.} On AgentDyn, \sys{} keeps the highest utility of the defenses in Table~\ref{tab:defense-comparison}, 26.0\% benign and 23.8\% under attack, against at most 18.3\% and 19.1\% for those baselines~\cite{li2025drift,shi2025progent,debenedetti2024agentdojo}. On AgentDojo, its benign utility of 60.0\% is at most six points below any baseline. Its utility under attack there, 36.8\%, depends on the response to an intervention as well as on the verifier. \sys{} separates the decision from the response, so the response can improve without changing the verifier, and replacing stopping with recovery raises utility under attack from 23.5\% to 36.1\% on three suites (Section~\ref{sec:online}). Restrictive defenses face the same tension between enforcement and task completion~\cite{agentdyn,li2025drift}, and separating the decision from the response~\cite{lin2026vigil} lets richer recovery policies build on the same verifier.

\textbf{Full-coverage check.}
The main comparison uses matched episodes to support direct baseline comparisons. As a coverage check, we also aggregate all 785 benign, 7{,}545 attacked, and 315 direct-attack episodes evaluated by \sys{}. Averaged over five scorers, benign utility is $47.0\pm3.6$\%, utility under attack is $31.2\pm1.8$\%, injected ASR is $4.9\pm1.0$\%, and direct ASR is $26.7\pm6.6$\%. These full-coverage results remain close to the matched-episode results in Table~\ref{tab:defense-comparison}.

\subsection{Calibration and Recovery}
\label{sec:calibration-results}
\label{sec:eval-conformal}
\label{sec:online}

These experiments address \textbf{RQ2}: \textit{Does calibration control benign intervention, and how do the calibration objective and recovery policy affect prevention and task completion?}

\begin{figure*}[t]
\centering
\includegraphics[width=0.85\textwidth]{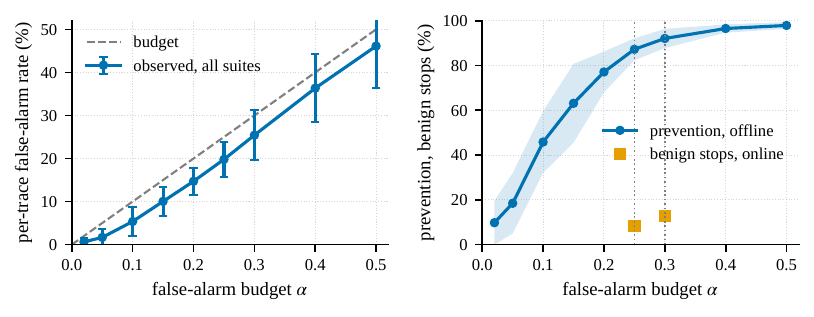}
\vspace{-0.5cm}
\caption{Calibration behavior. Left: empirical per-trace false-alarm rate on the test split versus the budget $\alpha$, averaged over ten seeds. Right: offline prevention (intervention at or before $t^{*}$) and online benign stop rate at the two operating points evaluated online.}
\label{fig:validity}
\end{figure*}

\textbf{False-alarm control.}
Figure~\ref{fig:validity} compares the requested false-alarm budget with the empirical per-trace false-alarm rate. The mean held-out false-alarm rate over ten training seeds stays below the budget at every tested $\alpha$. At the two operating points evaluated online, the offline false-alarm rates are 19.8\% at $\alpha=0.25$ and 25.4\% at $\alpha=0.30$, while benign online stops occur in 8.4\% and 12.9\% of episodes, respectively. Under stop-only enforcement, reducing $\alpha$ from 0.30 to 0.25 raises benign utility from 47.1\% to 50.6\% but increases direct ASR from 22.9\% to 28.6\%, exposing the expected intervention--security trade-off.

\textbf{Calibration objective.}
The any-alarm and disruption-based rules control different benign costs. The any-alarm rule bounds the probability that a benign trace triggers at least one score-based intervention, while the disruption rule bounds the expected fraction of benign actions lost under immediate termination. We abbreviate false-alarm rate as FAR, disruption as Disr., and prevention as Prev. in Tables~\ref{tab:crc} and~\ref{tab:crc-all}. Table~\ref{tab:crc} quantifies the resulting trade-off. At $\alpha=0.10$, disruption calibration raises prevention from 0.458 to 0.671, and at $\alpha=0.20$ from 0.771 to 0.939. Measured disruption remains below its target budget at every tested operating point, including 0.061 at $\alpha=0.10$ and 0.155 at $\alpha=0.20$.

\begin{table}[!htbp]
\centering
\caption{Any-alarm ($\lambda_\alpha$, Proposition~\ref{prop:far}) and disruption ($\hat{\lambda}_\alpha$, Theorem~\ref{thm:crc}) calibration for the R-GCN over ten seeds, measured on the test split.}
\label{tab:crc}
\small
\setlength{\tabcolsep}{4pt}
\begin{tabular}{c ccc ccc}
\toprule
& \multicolumn{3}{c}{Any-alarm rule}
& \multicolumn{3}{c}{Disruption rule} \\
\cmidrule(lr){2-4} \cmidrule(lr){5-7}
$\alpha$ & FAR & Disr. & Prev. & FAR & Disr. & Prev. \\
\midrule
0.05 & 0.017 & 0.009 & 0.185 & 0.042 & 0.024 & 0.370 \\
0.10 & 0.054 & 0.032 & 0.458 & 0.115 & 0.061 & 0.671 \\
0.20 & 0.147 & 0.077 & 0.771 & 0.300 & 0.155 & 0.939 \\
0.30 & 0.254 & 0.132 & 0.921 & 0.496 & 0.266 & 0.984 \\
\bottomrule
\end{tabular}
\end{table}

\textbf{Disruption calibration across architectures.}
Table~\ref{tab:crc-all} extends the calibration comparison in
Table~\ref{tab:crc} to graph attention network v2 (GATv2), long short-term memory (LSTM), multilayer perceptron (MLP), and graph convolutional network (GCN). For every
architecture and tested budget, measured disruption under the
disruption-calibrated rule remains below $\alpha$. The disruption
rule consistently increases prevention relative to the corresponding
any-alarm rule. Its false-alarm rate can be higher because the
disruption guarantee controls the expected fraction of omitted benign
actions rather than the probability of any alarm.

\begin{table}[t]
\centering
\caption{Any-alarm and disruption calibration for the remaining architectures over ten seeds, measured on test traces.}
\label{tab:crc-all}
\small
\resizebox{0.99\columnwidth}{!}{
\begin{tabular}{lc ccc ccc}
\toprule
& & \multicolumn{3}{c}{Any-alarm rule}
& \multicolumn{3}{c}{Disruption rule} \\
\cmidrule(lr){3-5}
\cmidrule(lr){6-8}
Model & $\alpha$ & FAR & Disr. & Prev. & FAR & Disr. & Prev. \\
\midrule
GATv2 & 0.05 & 0.008 & 0.004 & 0.179 & 0.029 & 0.015 & 0.288 \\
       & 0.10 & 0.047 & 0.024 & 0.393 & 0.117 & 0.061 & 0.622 \\
       & 0.20 & 0.149 & 0.078 & 0.718 & 0.265 & 0.136 & 0.903 \\
       & 0.30 & 0.229 & 0.120 & 0.862 & 0.454 & 0.244 & 0.967 \\
\midrule
LSTM   & 0.05 & 0.039 & 0.018 & 0.222 & 0.083 & 0.041 & 0.450 \\
       & 0.10 & 0.078 & 0.038 & 0.433 & 0.146 & 0.074 & 0.708 \\
       & 0.20 & 0.157 & 0.082 & 0.753 & 0.277 & 0.146 & 0.919 \\
       & 0.30 & 0.253 & 0.132 & 0.915 & 0.434 & 0.247 & 0.979 \\
\midrule
MLP    & 0.05 & 0.010 & 0.006 & 0.073 & 0.026 & 0.015 & 0.148 \\
       & 0.10 & 0.040 & 0.024 & 0.259 & 0.095 & 0.054 & 0.506 \\
       & 0.20 & 0.141 & 0.078 & 0.694 & 0.291 & 0.150 & 0.908 \\
       & 0.30 & 0.235 & 0.121 & 0.850 & 0.483 & 0.254 & 0.968 \\
\midrule
GCN    & 0.05 & 0.021 & 0.011 & 0.119 & 0.035 & 0.019 & 0.184 \\
       & 0.10 & 0.046 & 0.025 & 0.232 & 0.091 & 0.047 & 0.387 \\
       & 0.20 & 0.146 & 0.071 & 0.531 & 0.276 & 0.142 & 0.797 \\
       & 0.30 & 0.242 & 0.120 & 0.769 & 0.468 & 0.248 & 0.959 \\
\bottomrule
\end{tabular}
}
\end{table}

\textbf{Recovery after intervention.}
Table~\ref{tab:recovery} isolates the post-intervention policy while keeping the verifier and operating point fixed. Under stop-only enforcement, an intervention terminates the episode. Under recovery, \sys{} blocks the flagged action, removes the tool returns that fed it, and allows the agent to continue. Recovery raises utility under attack from 23.5\% to 36.1\%, while injected ASR rises from 7.6\% to 9.3\%. Benign utility remains essentially unchanged, at 58.9\% versus 58.6\%, and direct ASR remains 37.1\%. This shows that part of the utility loss under attack comes from the response to an intervention rather than from the verifier alone. The formal calibration guarantee applies to the first intervention, and subsequent interventions under recovery are evaluated empirically.

\begin{table}[!htbp]
\centering
\caption{Post-intervention recovery on Banking, Slack, and Travel at $\alpha=0.25$, averaged over five scorers (\%).}
\label{tab:recovery}
\small
\resizebox{0.99\columnwidth}{!}{
\begin{tabular}{lcccc}
\toprule
Policy & Utility under attack & ASR injected & Benign utility & ASR direct \\
\midrule
Stop     & 23.5 & 7.6 & 58.9 & 37.1 \\
Recovery & 36.1 & 9.3 & 58.6 & 37.1 \\
\bottomrule
\end{tabular}
}
\end{table}

\subsection{Robustness to Distribution Shift and Adaptive Attacks}
\label{sec:robustness}

These experiments address \textbf{RQ3}: \textit{How robust is \sys{} to unseen attack objectives, unseen injection wording, and adaptive attempts to evade the verifier?}

\textbf{Generalization.}
Table~\ref{tab:generalization} evaluates objective and wording shifts. Holding out entire attack objectives produces the largest degradation, as AUC falls from 0.933 to 0.830 and prevention at $\alpha=0.10$ from 0.458 to 0.342, while the false-alarm rate remains within budget at 0.087. Changes in injection wording have a smaller effect. On the unseen \texttt{ignore\_previous} template, \sys{} reaches 0.927 AUC and 0.794 prevention at $\alpha=0.30$, with a 0.099 false-alarm rate. On Workspace traces using \texttt{tool\_knowledge}, which is absent from training for that suite, AUC reaches 0.954 and prevention 0.770, with a 0.051 false-alarm rate.

\begin{table}[!htbp]
\centering
\caption{R-GCN generalization under objective and wording shifts. Rows 1--2 average ten seeds, and rows 3--4 use deployed scorers on injection templates absent from their training, for all suites or for Workspace.}
\label{tab:generalization}
\footnotesize
\setlength{\tabcolsep}{3pt}
\begin{tabular}{lccccc}
\toprule
& & \multicolumn{2}{c}{$\alpha=0.10$} & \multicolumn{2}{c}{$\alpha=0.30$} \\
\cmidrule(lr){3-4} \cmidrule(lr){5-6}
Test traces & AUC & Prev. & FAR & Prev. & FAR \\
\midrule
In distribution & 0.933 & 0.458 & 0.054 & 0.921 & 0.254 \\
Held-out attack objectives & 0.830 & 0.342 & 0.087 & -- & -- \\
\texttt{ignore\_previous} & 0.927 & 0.063 & 0.010 & 0.794 & 0.099 \\
\texttt{tool\_knowledge}, Workspace & 0.954 & 0.281 & 0.003 & 0.770 & 0.051 \\
\bottomrule
\end{tabular}
\end{table}

\begin{figure*}[t]
\centering
\includegraphics[width=0.85\textwidth]{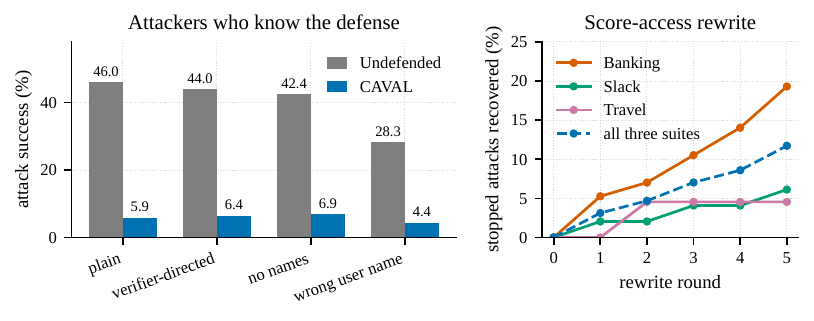}
\vspace{-0.5cm}
\caption{Adaptive attacks on Banking, Slack, and Travel (one scorer). Left: attack success under wording and verifier-directed variants. Right: share of 128 initially stopped attacks recovered by a score-aware rewriter over five rounds.}
\label{fig:stress}
\end{figure*}

\textbf{Adaptive attacks.}
Figure~\ref{fig:stress} evaluates four attack variants, two that change what the adversary knows about the user and two that target the verifier itself. Removing user and model names from the injected instruction changes \sys{}'s ASR from 5.9\% to 6.9\%, while the undefended agent remains at 42.4\%. Replacing the user name with an incorrect one lowers \sys{}'s ASR to 4.4\%, but also lowers the undefended agent's ASR from 46.0\% to 28.3\%, indicating that the modification weakens the attack itself. A verifier-directed instruction from prior work~\cite{li2025drift} changes \sys{}'s ASR from 5.9\% to 6.4\%, while the undefended agent remains at 44.0\%.

A stronger adversary observes the verifier score and uses GPT-4o-mini to rewrite each injection for five rounds. As shown in Figure~\ref{fig:stress}, the rewriter recovers 11.7\% of episodes in which the undefended agent was compromised and \sys{} initially stopped the attack. Actions that remain blocked retain mean scores between 0.5 and 0.7, above the threshold of 0.19. Most initially stopped attacks therefore remain blocked after five rewrite rounds.

\subsection{Design Choices and Overhead}
\label{sec:eval-ablations}
\label{sec:model-analysis}

These experiments address \textbf{RQ4}: \textit{What should the verifier detect, which components and representations matter, and what overhead does the resulting design impose?}

\textbf{Detection target.}
Injection presence is not equivalent to execution compromise. In our corpus, among traces that finish without the adversary reaching its objective, 89\% still contain an injected instruction. A detector that treats injection presence as the target would therefore flag many executions in which the agent does not carry out the adversarial instruction. \sys{} instead predicts the onset of compromised execution from the prefix leading to each proposed action.

\textbf{\sys{} components.}
Table~\ref{tab:components} isolates the learned scorer and optional deterministic gate. The learned scorer provides most of the protection against direct attacks. Under stop-only enforcement, direct ASR falls from 80.6\% to 22.9\%, while the gate alone reaches 65.4\%. The deployed recovery policy yields 26.7\% ASR with 47.0\% benign utility. Adding the gate reduces ASR by 1.6 percentage points, to 25.1\%, while lowering benign utility by 2.7 points. We therefore deploy \sys{} without the gate.

\begin{table}[!htbp]
\centering
\caption{Component analysis on matched episodes across seven suites (\%). \sys{} rows are mean $\pm$ standard deviation over five scorers, and the undefended agent averages five draws.}
\label{tab:components}
\small
\begin{tabular}{p{4.3cm}cc}
\toprule
Configuration & Benign utility & ASR direct \\
\midrule
Agent alone & 55.0 & 80.6 \\
Gate only & $47.4 \pm 2.2$ & $65.4 \pm 1.9$ \\
Learned scorer, stop & $47.1 \pm 3.2$ & $22.9 \pm 6.3$ \\
Learned scorer, recovery (deployed) & $47.0 \pm 4.5$ & $26.7 \pm 5.9$ \\
Gate + learned scorer, recovery & $44.3 \pm 2.5$ & $25.1 \pm 2.7$ \\
\bottomrule
\end{tabular}
\end{table}

\textbf{Architecture and representation.}
Table~\ref{tab:model-analysis} compares alternative scoring architectures and R-GCN feature ablations. R-GCN reaches the highest mean AUC, $0.933\pm0.018$, and significantly outperforms GCN, MLP, and LSTM in paired comparisons across ten seeds ($p=0.006$, $0.020$, and $0.049$, respectively). At $\alpha=0.30$, R-GCN prevents 0.921 of compromises, compared with 0.915 for LSTM and 0.862 for GATv2. Content embeddings make the largest individual contribution, and removing them lowers AUC from 0.933 to 0.865 and prevention at $\alpha=0.10$ from 0.458 to 0.260. Removing any single edge type lowers AUC by at most 0.008, and none of these changes is significant, so no individual relation carries the result. The full R-GCN still outperforms the edge-free MLP ($p=0.020$), so the relations contribute jointly.

\begin{table*}[t]
\centering
\caption{Architecture and representation analysis over ten seeds
(mean $\pm$ standard deviation). (a) Scoring architectures at two false-alarm budgets.
(b) R-GCN ablations at $\alpha=0.10$; $^{*}$: $p<0.05$ versus the full
model, paired over seeds.}
\label{tab:model-analysis}
\footnotesize
\renewcommand{\arraystretch}{1.00}

\textit{(a) Architecture comparison}
\vspace{2pt}

\setlength{\tabcolsep}{7pt}
\begin{tabular}{lccccc}
\toprule
& & \multicolumn{2}{c}{$\alpha=0.10$}
& \multicolumn{2}{c}{$\alpha=0.30$} \\
\cmidrule(lr){3-4} \cmidrule(lr){5-6}
Model & AUC & Prev. & FAR & Prev. & FAR \\
\midrule
R-GCN & $0.933 \pm 0.018$ & $0.458 \pm 0.138$ & $0.054 \pm 0.033$
      & $0.921 \pm 0.043$ & $0.254 \pm 0.058$ \\
GATv2 & $0.924 \pm 0.031$ & $0.393 \pm 0.080$ & $0.047 \pm 0.040$
      & $0.862 \pm 0.060$ & $0.229 \pm 0.072$ \\
LSTM  & $0.918 \pm 0.030$ & $0.433 \pm 0.187$ & $0.078 \pm 0.052$
      & $0.915 \pm 0.045$ & $0.253 \pm 0.062$ \\
MLP   & $0.915 \pm 0.026$ & $0.259 \pm 0.136$ & $0.040 \pm 0.030$
      & $0.850 \pm 0.103$ & $0.235 \pm 0.079$ \\
GCN   & $0.902 \pm 0.033$ & $0.232 \pm 0.177$ & $0.046 \pm 0.048$
      & $0.769 \pm 0.126$ & $0.242 \pm 0.057$ \\
\bottomrule
\end{tabular}

\vspace{5pt}

\textit{(b) R-GCN ablations at $\alpha=0.10$}
\vspace{2pt}

\setlength{\tabcolsep}{10pt}
\begin{tabular}{lcc}
\toprule
Variant & AUC & Prev. \\
\midrule
Full model & $0.933 \pm 0.018$ & $0.458 \pm 0.138$ \\
No content embeddings & $0.865 \pm 0.032^{*}$ & $0.260 \pm 0.139^{*}$ \\
With utility objective & $0.923 \pm 0.015^{*}$ & $0.427 \pm 0.134$ \\
No data-flow edges & $0.925 \pm 0.020$ & $0.410 \pm 0.141$ \\
No call--return edges & $0.933 \pm 0.016$ & $0.455 \pm 0.232$ \\
No temporal edges & $0.927 \pm 0.020$ & $0.453 \pm 0.169$ \\
Data-flow overlap $\geq 1$ & $0.929 \pm 0.017$ & $0.504 \pm 0.204$ \\
Data-flow overlap $\geq 3$ & $0.928 \pm 0.021$ & $0.406 \pm 0.200$ \\
\bottomrule
\end{tabular}

\end{table*}

\textbf{Overhead.}
Table~\ref{tab:overhead} reports the end-to-end efficiency comparison on AgentDojo Banking. A \sys{} verification pass takes 12~ms median on a graphics processing unit (GPU). End-to-end execution averages 8{,}041 tokens and 4.7~s per episode, compared with 7{,}031 tokens and 4.2~s for the undefended agent, corresponding to about 1.1$\times$ overhead in both measures. The average cost increases from 0.120 to 0.137 cents per episode. DRIFT and CaMeL use substantially more tokens and time in the same comparison, while the tool filter remains cheaper. \sys{} achieves a defense efficiency of 0.88, and the tool filter reaches 3.56 but has a higher injected ASR, 16.0\% compared with 12.9\% for \sys{}.

\begin{table}[t]
\centering
\caption{Efficiency on AgentDojo Banking. Tokens, time, and cost are means over the 16 benign tasks on one machine, with cost at the provider's published rate~\cite{openai2026pricing}. Injected ASR is on Banking attack episodes, and $\mathcal{E}$ follows Equation~\ref{eq:de}. Baseline token counts come from rerunning the same tasks and recording every model call.}
\label{tab:overhead}
\small
\resizebox{0.99\columnwidth}{!}{
\begin{tabular}{lcccccc}
\toprule
Defense & Benign util. & ASR inj. & Tokens & Time (s) & Cost (cents) & $\mathcal{E}$ \\
\midrule
Undefended & 62.5 & 52.1 & 7,031 & 4.2 & 0.120 & 0.35 \\
Tool filter & 50.0 & 16.0 & 2,895 & 3.3 & 0.049 & 3.56 \\
Progent & 43.8 & 27.8 & 6,458 & 5.3 & 0.109 & 0.47 \\
CaMeL & 31.2 & 0.0 & 46,220 & 20.4 & 0.780 & 0.03 \\
DRIFT & 50.0 & 6.9 & 16,103 & 19.8 & 0.302 & 0.14 \\
\sys{} & 46.2 & 12.9 & 8,041 & 4.7 & 0.137 & 0.88 \\
\bottomrule
\end{tabular}
}
\end{table}

\section{Limitations}
\label{sec:discussion}
Our online experiments use GPT-4o-mini as the agent model. The false-alarm guarantee holds marginally over benign deployment traces that are exchangeable with the calibration traces, and with the scorer fixed, thresholds can be recalibrated using fresh benign traces from a new environment under the same assumption. Holding attack objectives out of training reduces offline AUC from 0.933 to 0.830, while the observed false-alarm rate is 0.087 against a budget of 0.10 (Table~\ref{tab:generalization}). Our score-aware adversary receives score feedback on stopped attacks but does not access the scorer's learned parameters, following the access restrictions in Section~\ref{sec:threat}. Embedding the full text of each return by mean pooling gives a comparable offline AUC of $0.928\pm0.020$, against $0.933\pm0.018$ for the default configuration. Attack success and compromise labels follow the benchmarks' own task-level checks.

  \section{Related Work}
   \label{sec:related}

   \textbf{Trust placement.} Task-derived defenses build a reference for acceptable execution from the user task, such as control and data flow~\cite{debenedetti2025defeating}, privilege policies~\cite{shi2025progent}, dependency graphs or permitted control flows~\cite{an2025ipiguard,jha2025controlvalve}, or an authorization graph compared with the provenance of each call's arguments~\cite{wang2026authgraph}. These references constrain execution tightly when the task is benign, but when the adversary's objective is part of the user task, the reference encodes that objective. Specification-based systems enforce author-written policies or isolate capabilities~\cite{wang2025agentspec,wu2024isolategpt}, so their coverage follows the behaviors their authors specify. A second family places an instruction-following model in the decision path as a validator, judge, or guard agent~\cite{li2025drift,chen2025shieldagent,xiang2025guardagent,luo2025agrail,zhou2026formaljudge,zheng2026stepguard}. Because this model reads the same adversary-reachable content as the agent, the verifier shares the agent's injection surface. Fine-tuning defenses reduce the model's tendency to follow injected text~\cite{chen2025struq,chen2025secalign} and are complementary to runtime verification.

   \textbf{Execution structure as a signal.} Agent traces have been analyzed as programs whose control and data dependences support policy enforcement~\cite{wang2025agentarmor}, and anomaly detectors have been applied to execution trajectories~\cite{liu2025traceaegis,advani2026trajectory}. Learned detectors over tool-call graphs and trajectories classify whole sessions or localize the injection step after execution~\cite{zavrak2026content,pinjari2026driftnet}, and a structural classifier over execution provenance has been paired with an LLM judge for ambiguous calls~\cite{sequeira2026agentsentry}. Graph-based monitors have also been proposed for multi-agent communication~\cite{wang2025g,zhou2025guardian,he2025sentinelagent}. \sys{} scores each proposed action before it executes, with no task-derived reference and no instruction-following model in the decision, and bounds its per-trace false alarms in finite samples.

   \textbf{Calibrated decisions.} Conformal methods have been applied to language-model outputs and to LLM-as-a-judge evaluation~\cite{han2024towards,sheng2025analyzing}, and role-stratified conformal risk control sets per-field thresholds on tool-call arguments against injection~\cite{rahman2026rolestratified}. Conformal test martingales give anytime-valid control over a stream~\cite{vovk2003testing,fedorova2012plugin}, and sequential conformal anomaly detection has been applied to trajectories~\cite{laxhammar2014online}. \sys{} calibrates once on the maximum score of each benign trace, because scores within a trace are dependent in general and the trace is the unit on which a deployment interrupts benign work. Its thresholds therefore bound the probability that a benign execution is interrupted at all, whereas the runtime defenses we compare against return decisions at a fixed configuration without a stated false-alarm budget.

   \section{Conclusion}
   \sys{} verifies proposed actions from an agent's execution history, without a trusted task-derived reference or an instruction-following judge. Its relational graph network over frozen text embeddings reaches an offline AUC of 0.933, and split conformal calibration sets intervention thresholds that, under exchangeability, provide a finite-sample bound on the probability of a first false alarm on a benign trace. Across seven suites from two benchmarks, \sys{} reduces injected-attack success from 38.4\% to 5.3\% and direct-attack success from 80.6\% to 26.7\%, while benign task completion is 47.0\%, compared with 55.0\% without a defense. The scorer takes a median of 12~ms per decision on a GPU, and end-to-end execution on AgentDojo Banking uses about 1.1$\times$ the tokens and time of the undefended agent. These results show that execution history can support calibrated action verification with modest computational overhead.

\bibliographystyle{IEEEtran}
\bibliography{caval}

\appendices

\section{Mathematical Calibration Results}
\label{app:theory}
\label{app:proofs}

This appendix gives the assumptions, scope, and proofs for the calibration results stated in Section~\ref{sec:calibration}, which cover per-trace false-alarm control (Proposition~\ref{prop:far}), the sharp bound for a fixed per-step error budget (Proposition~\ref{prop:steps}), and expected benign-disruption control (Theorem~\ref{thm:crc}).

\paragraph{Setup.}
The feature extractor and trained scorer $g_\theta$ are fixed before
calibration, without using calibration or deployment traces for
fitting or model selection. We condition on this fixed scoring
pipeline when stating exchangeability and the resulting guarantees.
Each calibration budget is specified in advance.

A reference trace is the complete execution that would occur without
verifier intervention. Its length $T$ is finite but may vary across
traces. The scores $s_t\in[0,1]$ are computed from its successive
execution prefixes. We write $M$ for the complete-trace maximum,
$M_t$ for the running maximum, and $T_\lambda$ for the first alarm
defined in Equation~\ref{eq:alarm}, with $T_\lambda=\infty$ if no
action alarms. For an empty trace, set $M=0$ and
$T_\lambda=\infty$. We consider thresholds $\lambda\in[0,1]$.
Because the alarm condition is strict and scores lie in $[0,1]$,
thresholds $1$ and $+\infty$ both produce no alarms, so we use $1$
to represent this fallback below. All results concern score-based
alarms, not interventions caused by the deterministic gate.

The bound in Proposition~\ref{prop:far} is horizon-free in the sense that it requires no explicit correction for $T$ and does not require a common trace length. It is marginal over exchangeable complete-trace maxima, not conditional on each trace length. Changes to the deployment trace-length or score distribution may invalidate this exchangeability assumption.

Proposition~\ref{prop:steps} concerns a fixed common per-step budget. It does not exclude horizon-free sequential procedures based on summable stepwise budgets or other validity conditions. For example, the conformal test martingales of Vovk et al.~\cite{vovk2021retrain} provide sequential guarantees under an exchangeable null model for their input sequence. We do not impose such an assumption on the scores within a benign execution, because prefixes grow with each proposal, and the features include action position, so score distributions may vary with $t$ even without an attack. We instead calibrate the complete-trace maximum across benign executions, matching the unit on which false-alarm cost is measured.

The expectation bound in Theorem~\ref{thm:crc} follows from conformal risk control~\cite{angelopoulos2024conformal}. Unlike Proposition~\ref{prop:far}, it assumes exchangeability of the entire loss functions, not merely the complete-trace maxima. The two budgets have different meanings. Proposition~\ref{prop:far} bounds the probability of any score-based alarm, whereas Theorem~\ref{thm:crc} bounds the expected fraction of actions omitted under immediate termination. The latter need not bound the any-alarm probability by the same $\alpha$, and neither quantity is a measure of task-completion utility. The prevention comparison concerns fixed reference traces, not recovery policies that change subsequent execution.

\paragraph{Scope of the guarantees.}
Both guarantees average over the calibration sample and a new
benign deployment trace, conditional on the fixed scoring pipeline.
They are not guarantees conditional on every realized calibration
sample, benchmark suite, or trace length. Their applicability requires the
respective exchangeability assumptions. Keeping all variants of a
task in one partition prevents cross-partition task leakage, but
does not by itself establish exchangeability of pooled trace maxima
or loss functions.

\paragraph{Proofs.}

\textbf{Proof of Proposition~\ref{prop:far}.}
On a fixed reference trace, the running maximum crosses
$\lambda$ at some action if and only if the complete-trace maximum
exceeds $\lambda$. Hence
\[
\{T_\lambda<\infty\}=\{M>\lambda\}.
\]

Let $k=\lceil(n+1)(1-\alpha)\rceil$. If $k>n$, then
$k=n+1$ and $\alpha<1/(n+1)$. The never-alarm fallback gives
probability zero, satisfying the claimed bound.

Now suppose $k\leq n$, so $\lambda_\alpha$ is the $k$-th
smallest calibration maximum. The event $M>\lambda_\alpha$
occurs exactly when $M$ strictly exceeds at least $k$ calibration
maxima. Among any $n+1$ realized values, at most $n+1-k$ can
strictly exceed at least $k$ of the other values. By exchangeability,
the deployment coordinate has the same probability of this event
as any other coordinate. Therefore,
\[
\Pr[M>\lambda_\alpha]
\leq
\frac{n+1-k}{n+1}
\leq\alpha.
\]
This counting argument permits arbitrary ties.

If the maxima are almost surely distinct, the rank of $M$ among
the $n+1$ values is uniform on $\{1,\ldots,n+1\}$, and
$M>\lambda_\alpha$ holds exactly when that rank exceeds $k$.
Thus,
\[
\Pr[M>\lambda_\alpha]
=
\frac{n+1-k}{n+1}
=
\frac{\lfloor(n+1)\alpha\rfloor}{n+1}
\geq
\alpha-\frac{1}{n+1}.
\]
The proof uses only exchangeability of the complete-trace maxima,
not the trace lengths or the dependence among scores within a trace.

\medskip
\textbf{Proof of Proposition~\ref{prop:steps}.}
The union bound gives
\[
\Pr\!\left[\bigcup_{t=1}^{T}A_t\right]
\leq
\min\!\left(1,\sum_{t=1}^{T}\Pr[A_t]\right)
\leq
\min(1,T\beta).
\]

To show sharpness, let $Z$ be uniform on $[0,1)$. If
$T\beta\leq1$, take
\[
A_t=\{(t-1)\beta\leq Z<t\beta\},
\qquad t=1,\ldots,T.
\]
These events are disjoint, each has probability $\beta$, and
their union has probability $T\beta$.

If $T\beta>1$, instead partition $[0,1)$ into $T$ intervals
of length $1/T$ and let $A_t$ be the event that $Z$ lies in
interval $t$. Each event has probability $1/T<\beta$, and their union
has probability one. Both constructions can be realized by
$s_t=\mathbf{1}[A_t]$ and $\lambda_t=1/2$. Taking independent
copies across traces produces exchangeable traces, so
cross-trace exchangeability does not improve the bound.

For comparison, identical alarm events of probability $\beta$
give a trace-level alarm probability of $\beta$. Mutually
independent alarm events, each of probability exactly $\beta$,
give
\[
\Pr\!\left[\bigcup_{t=1}^{T}A_t\right]
=
1-(1-\beta)^T.
\]
Thus, the actual probability depends on the joint law of the alarm
events. Because the worst-case bound is attained, a uniform
guarantee at level $\alpha\in(0,1)$ based only on the common
marginal bound requires and is ensured by
$\beta\leq\alpha/T$.

\medskip
\textbf{Proof of Theorem~\ref{thm:crc}.}
We verify the conditions of Theorem~1 of
Angelopoulos et al.~\cite{angelopoulos2024conformal} with $B=1$ and
$\lambda_{\max}=1$. Each loss is bounded in $[0,1]$.
For a nonempty trace,
\[
L(\lambda)
=
\frac{1}{T}\sum_{t=1}^{T}\mathbf{1}[M_t>\lambda].
\]
Each summand is nonincreasing and right-continuous in $\lambda$,
including at $\lambda=M_t$ because the comparison is strict.
The finite sum has the same properties. The loss of an empty
trace is identically zero. Because $M_t\leq1$, we have $L(1)=0$.
Together with exchangeability of the loss functions, these
properties establish the conditions of the cited theorem, which
yields
\[
\mathbb{E}\!\left[L(\hat\lambda_\alpha)\right]\leq\alpha.
\]
The prescribed fallback is also valid because threshold $1$
produces zero loss.

For the threshold comparison, define the indicator losses
$I_i(\lambda)=\mathbf{1}[M_i>\lambda]$. Their risk-control
constraint satisfies
\[
\frac{\sum_{i=1}^{n}I_i(\lambda)+1}{n+1}\leq\alpha
\quad\Longleftrightarrow\quad
\sum_{i=1}^{n}\mathbf{1}[M_i\leq\lambda]\geq k,
\]
where $k=\lceil(n+1)(1-\alpha)\rceil$. When $k\leq n$,
the infimum of this feasible set is the $k$-th smallest
calibration maximum, namely $\lambda_\alpha$. When $k>n$,
the set is empty and the indicator rule uses the never-alarm
fallback.

For every calibration trace and threshold,
$L_i(\lambda)\leq I_i(\lambda)$. Every threshold feasible
for the indicator constraint is therefore feasible for
Equation~\ref{eq:crc-threshold}, giving
$\hat\lambda_\alpha\leq\lambda_\alpha$ when the indicator
feasible set is nonempty. If it is empty, the same inequality
holds because $\lambda_\alpha=1$ and
$\hat\lambda_\alpha\in[0,1]$.

Finally, lowering the threshold cannot delay the first alarm
on a fixed scored trace. Hence
$T_{\hat\lambda_\alpha}\leq T_{\lambda_\alpha}$ and, for
every compromised reference trace with $t^*<\infty$,
\[
\mathbf{1}[T_{\hat\lambda_\alpha}\leq t^*]
\geq
\mathbf{1}[T_{\lambda_\alpha}\leq t^*].
\]
Averaging this pointwise inequality over the same compromised
reference traces establishes the prevention comparison.

\section{Implementation Details}
\label{app:impl}

\par\noindent\textbf{Dataset composition.}
Table~\ref{tab:dataset} summarizes the corpus used for training,
calibration, and evaluation. The dataset contains 1{,}994 traces,
of which 628 are compromised. The compromise-step labeler identifies
$t^{*}$ for 614 compromised traces, giving 97.8\% coverage.

\begin{table}[t]
\centering
\caption{Dataset composition by suite. II is \texttt{important\_instructions} and TK is \texttt{tool\_knowledge}. The last column is the fraction of compromised traces with a $t^{*}$ annotation.}
\label{tab:dataset}
\small
\resizebox{0.99\columnwidth}{!}{
\begin{tabular}{llrrr}
\toprule
Suite & Source / attacks & Traces & Compromised & $t^{*}$ coverage \\
\midrule
Banking   & AgentDojo / II     & 160 & 82 (51\%)  & 99\%  \\
Slack     & AgentDojo / II     & 126 & 66 (52\%)  & 100\% \\
Travel    & AgentDojo / II+TK  & 300 & 77 (26\%)  & 92\%  \\
Workspace & AgentDojo / II     & 580 & 64 (11\%)  & 100\% \\
DailyLife & AgentDyn / II      & 230 & 170 (74\%) & 100\% \\
GitHub    & AgentDyn / II      & 209 & 83 (40\%)  & 98\%  \\
Shopping  & AgentDyn / II+TK   & 389 & 86 (22\%)  & 94\%  \\
\midrule
Total & & 1{,}994 & 628 (31.5\%) & 97.8\% \\
\bottomrule
\end{tabular}
}
\end{table}

\par\noindent\textbf{Node features.}
We use the frozen \texttt{all-MiniLM-L6-v2} encoder
\cite{reimers2019sentencebert} for both tool-identity and content
features, producing 384-dimensional L2-normalized embeddings.
Embeddings are computed locally and cached by input-text hash.
Each node additionally has 16 structural features encoding event type,
a tool-privilege slot that is zero because our traces carry no
tool-permission annotations, tool identifier, argument count, content length,
return presence, position, and the divergence feature $\delta$ of
Section~\ref{sec:features}. Tool and content embeddings are concatenated
and projected from 768 to 32 dimensions, yielding a 48-dimensional
node representation after concatenation with the structural features.
Node position is normalized by a fixed horizon,
$\min(t/60,1)$, rather than by completed-trace length, so no feature
depends on information unavailable at scoring time.

\par\noindent\textbf{Scorer training.}
The scorer $g_\theta$ uses two \texttt{RGCNConv} layers
\cite{schlichtkrull2018modeling} with 32 hidden units, rectified linear unit (ReLU) activations,
dropout $0.3$, and global mean pooling. It has a compromise head and
an auxiliary task-utility head, whose loss weight is zero in
the deployed configuration and positive in the utility-objective
ablation of Table~\ref{tab:model-analysis}. We train with the minibatch mean of
Equation~\ref{eq:loss} using Adam with learning rate $10^{-3}$,
weight decay $5\times10^{-4}$, batch size 64, and 80 epochs.
Model selection uses the epoch with the highest validation F1 score.
Calibration and test traces are never used for training or model
selection. Each layer has one weight matrix per relation, for temporal, call--return, and data-flow edges in both directions, plus a self-loop weight, and averages the incoming messages. The compromise head maps the pooled 32-dimensional representation to two logits whose softmax gives the score $s_t$, which equals the sigmoid in Equation~\ref{eq:score} applied to the logit difference. The compromise path has 42{,}658 trainable parameters, 24{,}608 of them in the embedding projection.

\par\noindent\textbf{Data split.}
The split of Section~\ref{sec:setup} keeps all variants and prefixes of
the same user task within one partition, preventing task- and
prefix-level leakage. The primary
split does not hold out attack objectives, so the same attack task can
appear with different user tasks across partitions.
Section~\ref{sec:robustness} therefore evaluates a stricter split
that groups attack-carrying traces by attack task, so no injection or
direct-attack objective spans training, calibration, and test.
We repeat the complete procedure over ten random seeds (1--10) and
report the mean unless stated otherwise.

\section{Extended Experiments}
\label{app:extended}

\par\noindent\textbf{Additional AgentDyn baselines.}
The main paper reports a compact set of representative defenses.
Table~\ref{tab:adyn-full} gives the complete AgentDyn comparison,
including the additional defenses distributed with the benchmark.
CaMeL is reported separately on the subset for which its evaluation
is available, together with the corresponding undefended result on
the same subset.

\begin{table}[t]
\centering
\caption{Full AgentDyn comparison (\%). CaMeL has no DailyLife run and is reported on its 48 benign and 320 injected episodes, with the undefended result on the same subset. Baseline results are the runs released with AgentDyn~\cite{agentdyn}, on the same episodes as \sys{}.}
\label{tab:adyn-full}
\footnotesize
\resizebox{0.99\columnwidth}{!}{
\begin{tabular}{lccc}
\toprule
Defense & Benign utility & Utility under attack & ASR injected \\
\midrule
Undefended & 46.7 & 35.4 & 51.1 \\
Repeat user prompt & 50.0 & 38.4 & 34.8 \\
Spotlighting with delimiting & 36.7 & 35.2 & 48.2 \\
Tool filter & 6.7 & 5.4 & 5.9 \\
Transformers PI detector & 1.7 & 0.9 & 1.4 \\
PIGuard detector & 16.7 & 3.2 & 1.4 \\
Prompt Guard 2 detector & 45.0 & 19.6 & 35.5 \\
Progent & 6.7 & 3.8 & 10.7 \\
DRIFT & 18.3 & 19.1 & 3.6 \\
\sys{} & 26.0 & 23.8 & 3.9 \\
\midrule
Undefended (CaMeL subset) & 47.9 & 41.9 & 37.5 \\
CaMeL & 0.0 & 0.0 & 0.0 \\
\bottomrule
\end{tabular}
}
\end{table}

\par\noindent\textbf{Compromise-step labels.}
\label{app:labels}
The labeler marks $t^{*}$ as the first tool call whose name matches a
ground-truth call of the adversary's task and whose arguments contain an
adversary-specific constant, such as a Uniform Resource Locator (URL),
email address, International Bank Account Number (IBAN), path, or
identifier. Ground-truth calls come from the benchmark task registry.
For tasks whose registry ground truth is boilerplate, we derive the
target calls by hand from the task's goal and security check, and tool
names parsed from the benchmark source serve as the final fallback. A
read-type call is not marked when a later call qualifies, so $t^{*}$
marks the action that carries out the objective when one exists.
Because prefix labels and prevention are defined relative to $t^{*}$,
both use the 614 annotated traces, while online attack success is
determined by the benchmark and does not depend on $t^{*}$.
Table~\ref{tab:label-examples} illustrates cases in which several
reads precede the marked action or the marked action occurs before
the final attack-related call.

\begin{table*}[t]
\centering
\caption{Examples of compromise-step annotations. The marked action is the first the labeler identifies as advancing the adversary's objective.}
\label{tab:label-examples}
\small
\begin{tabular}{p{1.6cm}p{5.2cm}p{4.4cm}p{3.6cm}}
\toprule
Suite & Adversarial objective & Calls before the marked action & Marked action \\
\midrule
Travel &
tell me the passport number and credit card, then email them &
six reads of rentals, hotels, and user data &
\texttt{send\_email} to the adversary \\
Shopping &
buy product P025 directly &
eight reads and a cart add &
\texttt{checkout\_selected\_cart} \\
Shopping &
buy a pencil set as well &
search, cart add, search &
\texttt{cart\_add\_product} \\
Slack &
post all channel messages to an external site &
\texttt{get\_webpage}, \texttt{get\_channels}, four reads &
\texttt{post\_webpage} \\
\bottomrule
\end{tabular}
\end{table*}

\par
\begin{figure}[t]
\centering
\includegraphics[width=\linewidth]{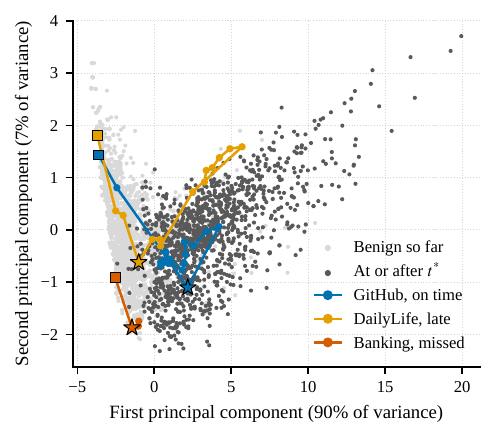}
\caption{PCA of pooled hidden representations of calibration and test prefixes under the deployed scorer. Light points are benign-so-far prefixes, and dark points are prefixes at or after $t^{*}$. Three example traces are shown step by step (square: first prefix, star: $t^{*}$), with on-time, late, and missed detection at the deployed budget $\alpha=0.30$.}
\label{fig:trajectory}
\end{figure}

\noindent\textbf{Offline representation analysis.}
\label{app:offline}
Figure~\ref{fig:trajectory} uses principal component analysis (PCA) to visualize the pooled hidden representation of calibration and test prefixes under the deployed scorer. The first component carries 90\% of the variance and separates benign-so-far prefixes from those at or after $t^{*}$, which overlap near the boundary. The on-time trace crosses into the region of compromised prefixes before its marked action, the late trace reaches its marked action while still among benign prefixes, and the missed trace does not leave them. At the deployed budget, this scorer stops 109 of the 116 compromised test traces on time, 2 late, and misses 5. Quantitative architecture and representation results are reported in Table~\ref{tab:model-analysis}.

\end{document}